\documentclass[letterpaper,twocolumn,10pt]{article}
\usepackage{usenix}

\usepackage{tikz}
\usepackage{amsmath}
\usepackage{subcaption}
\usepackage{booktabs}
\usepackage{enumitem}
\usepackage{algorithm}
\usepackage[noend]{algpseudocode}

\usepackage{filecontents}

\newcommand{\step}[1]{\tikz[baseline=(c.base)]\node[circle,fill=black,text=white,inner sep=0.5pt,minimum size=1.6ex,font=\scriptsize\bfseries\sffamily](c){#1};} 

\begin{document}

\date{}

\title{\Large \bf \textsc{Noah}: Rethinking Thrashing in CXL Tiered Memory}

\author{
{\rm Chih-Hsuan Chen}\\
National Taiwan University
\and
{\rm Tei-Wei Kuo}\\
National Taiwan University
\and
{\rm Yuan-Hao Chang}\\
National Taiwan University
} 

\maketitle

\begin{abstract}
CXL tiered memory keeps hot pages in local DRAM and cold pages in slower CXL memory.
State-of-the-art tiering systems \emph{thrash}, moving pages back and forth, both when the hot set overflows the fast tier and when bandwidth contention inverts the tiers' latencies.
We trace thrashing to two root causes: policies are \emph{noise-blind}, acting on sparse PEBS samples, and \emph{cost-blind}, migrating pages that do not stay long enough to repay it.
\textsc{Noah} denoises each page's hotness with a hierarchical Gamma--Poisson model that borrows information across pages rather than over time; on GUPS, its error is 16\% of the true rate, versus 74\% for the best EWMA, which adapts $13\times$ more slowly.
\textsc{Noah} then migrates a page only once the benefit accumulated over its \emph{persistence time}, how long it has stayed hot or cold, exceeds the migration cost, scaled by the current thrashing level.
Under overflow, \textsc{Noah} migrates 11--27$\times$ fewer pages than state-of-the-art systems, yet reacts to phase changes as promptly as the most aggressive.
Under inversion, \textsc{Noah} settles at the balance point while Colloid keeps migrating, and runs up to 32\% faster than Colloid.
\textsc{Noah} is the only system faster than no tiering on all ten real workloads.
\end{abstract}

\section{Introduction}
\label{sec:intro}
\begin{figure}[t]
    \centering
    \includegraphics[width=\columnwidth]{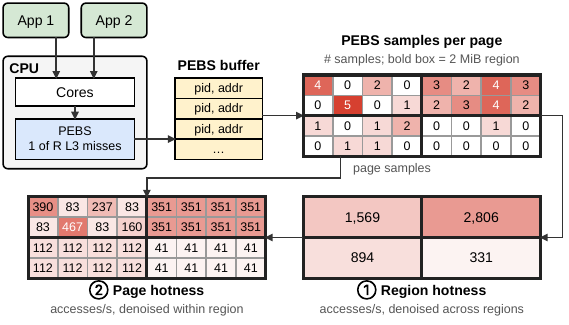}
    \caption{Denoising in \textsc{Noah} (toy example): \protect\step{1}~regions are calibrated against all regions, \protect\step{2}~pages against their region. Evenly spread samples (top right) are flattened; skewed ones (top left) are kept.}
    \label{fig:denoise}
\end{figure}

Workloads such as vector search, whose billion-scale datasets need tens of terabytes of memory~\cite{jang2023cxlanns}, and deep learning recommendation models (DLRMs) with large embedding tables~\cite{naumov2019dlrm} keep pushing memory demand higher~\cite{maruf2023tpp}.
DDR-attached DRAM cannot keep up~\cite{sun2025m5}: DIMM capacity scaling lags behind growing core counts~\cite{zhong2024memstrata}, although DRAM already accounts for up to half of server cost and up to 25\% of it is left \emph{stranded} once all cores are allocated~\cite{li2023pond}.
Compute Express Link (CXL) addresses both problems by attaching additional memory, possibly pooled across servers, that CPUs access with cacheable loads and stores and that the OS sees as a CPU-less NUMA node~\cite{cxl-spec,li2023pond,zhong2024memstrata,maruf2023tpp}.
CXL memory, however, has roughly $2\times$ the load-to-use latency of local DRAM~\cite{sun2023demystifying,zhong2024memstrata}.
Because much of an application's allocated memory is idle at any given time~\cite{maruf2023tpp,lagar2019sdfm,weiner2022tmo}, a \emph{tiered memory} system keeps hot pages in local DRAM (the fast tier), places colder pages in CXL memory (the slow tier), and migrates pages between the tiers as access patterns change~\cite{agarwal2017thermostat,maruf2023tpp,raybuck2021hemem,lee2023memtis,vuppalapati2024colloid,xiang2024nomad,duraisamy2023tmts,sha2023vtmm}.

However, migration is costly: a migrating page must be unmapped, copied, and remapped~\cite{xiang2024nomad}, so a migration pays off only if the page then stays in its new tier long enough.
Otherwise, pages \emph{thrash} between the tiers.
The most familiar case is \emph{overflow thrashing}, which occurs when the hot set exceeds the fast tier.
NOMAD finds that TPP then never converges and performs worse than not migrating at all~\cite{xiang2024nomad}.
We observe the same in NUMA Balancing Tiering (NBT)~\cite{linux-numa-balancing}, the tiering mode of mainline Linux, which has merged much of TPP~\cite{maruf2023tpp}: on DLRM, NBT runs $1.6\times$ slower than placing all memory in the slow tier, as 52\% of promoted pages are demoted back within 2\,s.

Thrashing also arises from bandwidth contention.
Colloid shows that contention can inflate the fast tier's loaded latency beyond the slow tier's, inverting the tiers, and therefore migrates pages until the two tiers' loaded latencies are balanced~\cite{vuppalapati2024colloid}.
Near this balance point, however, the migrations themselves keep flipping the inversion: moving hot pages to the slow tier relieves the contention, so the fast tier becomes faster again and the pages are moved back, which restores the contention.
On GUPS~\cite{luszczek2006hpcc}, we find that Colloid keeps promoting and demoting pages in this cycle without converging and ends up slower than no tiering, although a migration near the balance point gains almost nothing; we call this \emph{inversion thrashing}.
TierTune similarly reports that on DLRM, Colloid reaches latency balance in only 20\% of attempts~\cite{lee2025tiertune}.

Unlike in DRAM--storage paging~\cite{denning1968thrashing}, this thrashing is avoidable, as leaving a load/store-accessible CXL page where it is is always valid; and unlike in NUMA systems, which can instead move threads to balance resource usage across nodes~\cite{wang2020nthread,lepers2015asymsched}, a CXL node has no CPUs, so the remedy is a policy that knows when not to migrate (\S\ref{sec:bg-thrashing}).

This paper presents \textsc{Noah} (\underline{no} thr\underline{a}s\underline{h}ing), a tiered memory system that avoids thrashing while still reacting quickly to phase changes.
We trace thrashing to two root causes.
First, existing policies are \emph{noise-blind}.
PEBS records only one of every $R$ hardware events, such as LLC misses, and since its overhead grows with the sampling frequency, systems set $R$ to hundreds or even tens of thousands~\cite{lee2023memtis,yadalam2025arms}, so a page's sample count is a noisy estimate of its access rate, most harmfully near the hot/cold boundary, where a few samples decide a page's tier.
Second, existing policies are \emph{cost-blind}: they do not check whether a migrated page stays in its new tier long enough to benefit, so a page that soon turns back gains too little to repay the migration cost.
This persistence is also what tells thrashing from a phase change: both produce bursts of migrations, but \textbf{only after a phase change do pages stay long enough to repay them}.

Existing systems trade reaction time for stability, and none can tell thrashing from a phase change when the two coexist, for example when the hot set shifts while it is already overflowing the fast tier.
Capping the migration rate~\cite{linux-numa-balancing,vuppalapati2024colloid} or cutting it once thrashing is detected~\cite{qi2025chrono,zhao2026equilibria} slows every migration alike, including those the phase change needs.
Smoothing hotness over time through periodic cooling~\cite{lee2023memtis,song2025hybridtier} or EWMAs~\cite{yadalam2025arms,kadekodi2025jenga} suppresses noise and briefly hot pages, but the longer the window, the more slowly it adapts to phase changes~\cite{song2025hybridtier}.
Recent systems combine fast and slow signals~\cite{song2025hybridtier,yadalam2025arms,xu2024flexmem}, yet such a hybrid is at best as accurate as its slower signal, and even slow windows cannot overcome PEBS noise.
ARMS does weigh benefit against cost, but predicts each page's hot duration from the average over all pages~\cite{yadalam2025arms}, which overestimates thrashing pages and underestimates pages in a new phase when the two coexist.

\textsc{Noah} addresses the two causes separately.
Against noise, it calibrates each page's hotness against the distribution of all pages with a hierarchical Gamma--Poisson model~\cite{gelman2013bda,efron1975stein} (Figure~\ref{fig:denoise}): \emph{if accesses are spread evenly, a page's samples are likely luck; if they are skewed, the page is likely truly hot}.
Because this borrows information across pages rather than over time, denoising no longer slows the reaction to phase changes.
Against cost-blindness, \textsc{Noah} treats how long a page has stayed hot or cold, its \emph{persistence time}, as evidence rather than as a forecast: it migrates a page only once the page has stayed hot (or cold) long enough to have repaid the migration.
How much evidence suffices follows how much the system is thrashing, which \textsc{Noah} learns from how many recent hot/cold flips reverted.
Under overflow, pages near the threshold flip back too soon to qualify; under inversion, the shrinking latency gap between the tiers shrinks every page's benefit until migration stops at the balance point; after a genuine phase change, pages persist and are migrated promptly.

This paper makes the following contributions:
\begin{itemize}
\item We identify two forms of thrashing in CXL tiered memory, overflow and inversion, and trace both to noise-blindness and cost-blindness.
\item We propose a hierarchical Gamma--Poisson model that denoises hotness across pages rather than over time; on GUPS, its error is 16\% of the true access rate and it recovers from a phase change in 7\,s (vs.\ 91\% and 30\,s for an EWMA with a 10\,s time constant).
\item We propose a persistence-aware cost--benefit model that decides whether a migration pays off from the page's own persistence time, scaled by system-wide thrashing.
\item We implement both in \textsc{Noah}, which avoids both forms of thrashing while reacting promptly to phase changes, and is up to 32\% faster than the best prior system. 
\end{itemize}

\section{Background and Motivation}
\label{sec:motivation}
We show that thrashing in CXL tiered memory is avoidable yet occurs (\S\ref{sec:bg-thrashing}), its two forms (\S\ref{sec:bg-overflow}, \S\ref{sec:bg-inversion}), and how PEBS noise makes policies noise-blind (\S\ref{sec:bg-noise}).
Like Colloid and ARMS~\cite{vuppalapati2024colloid,yadalam2025arms}, the last three use GUPS to isolate each scenario and know every page's true access rate; all experiments run on the testbed of \S\ref{sec:setup}.

\subsection{Thrashing}
\label{sec:bg-thrashing}
\begin{figure}[t]
    \centering
    \begin{subfigure}[b]{0.49\columnwidth}
        \centering
        \includegraphics{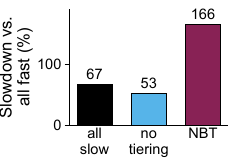}
        \caption{Slowdown vs.\ all fast}
        \label{fig:mot-dlrm-perf}
    \end{subfigure}\hfill
    \begin{subfigure}[b]{0.49\columnwidth}
        \centering
        \includegraphics{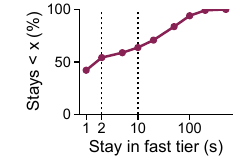}
        \caption{Stay of promoted pages}
        \label{fig:mot-dlrm-stay}
    \end{subfigure}
    \caption{NBT on DLRM inference with a hot set twice the fast tier and no phase change. (a) Slowdown relative to all memory in the fast tier. (b) CDF of how long promoted pages stay in the fast tier before being demoted.}
    \label{fig:mot-dlrm}
\end{figure}
\begin{figure}[t]
    \centering
    \includegraphics{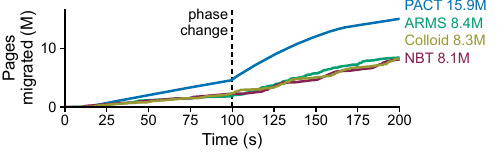}
    \caption{Cumulative pages migrated on GUPS with a 24\,GiB hot set and a 16\,GiB fast tier. The hot set moves once, at 100\,s.}
    \label{fig:mot-overflow}
\end{figure}
\begin{figure}[t]
    \centering
    \includegraphics{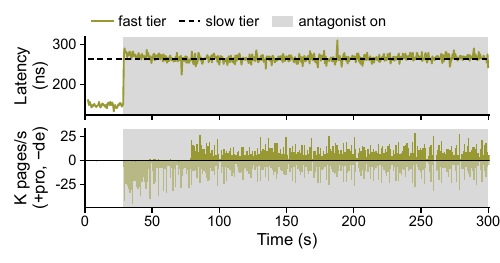}
    \caption{Colloid on GUPS, whose working set fits in either tier, with a 13-thread bandwidth antagonist on the fast tier (gray: antagonist on). Top: loaded latency of the fast and slow tiers as measured by Colloid. Bottom: pages promoted (positive) and demoted (negative) per second.}
    \label{fig:mot-inversion}
\end{figure}
Denning defined thrashing as severe performance degradation or collapse caused by too much paging~\cite{denning1968thrashing}.
In DRAM--storage paging, a page can be used only in main memory, and fetching it from storage takes orders of magnitude longer than a memory access.
When the working sets of active processes exceed main memory, they keep evicting each other's pages; Denning prevents this by keeping every active process's working set~\cite{denning1968workingset} in memory, running fewer processes or adding memory~\cite{denning1968thrashing}, since paging itself cannot be skipped.

CXL tiered memory changes this.
The slow tier is accessed with ordinary loads and stores at roughly $2\times$ the latency of local DRAM~\cite{zhong2024memstrata}, so a page can be used wherever it is, and migration is an optimization rather than a necessity.
\emph{Thrashing therefore occurs only because the migration policy chooses to migrate, and a policy that declines unprofitable migrations can avoid it.}
NUMA systems can also rebalance by placing threads, treating memory migration as a costly step to minimize~\cite{wang2020nthread,lepers2015asymsched}, but a CXL memory node has no CPUs~\cite{maruf2023tpp}, so page migration is the policy's only lever.

Yet existing policies do thrash.
We run DLRM~\cite{naumov2019dlrm}, a deep learning recommendation model whose embedding tables dominate its memory footprint, in inference mode with eight tables of 10\,M rows and 64 dimensions each (a 19.4\,GiB footprint).
90\% of the embedding lookups go to a hot set of 40\% of each table's rows, which stays fixed throughout the run, so there is no phase change.
The fast tier holds one fifth of the footprint (fast:slow $=1{:}4$), so the hot set is about twice the fast tier.
Under NBT, DLRM runs $1.6\times$ slower than with all memory in the slow tier and $1.7\times$ slower than with no tiering (Figure~\ref{fig:mot-dlrm-perf}), while NBT migrates 48.8\,M pages (about 186\,GiB, roughly ten times the footprint) in 673\,s.
These migrations do not stick: 52\% of promoted pages are demoted back within 2\,s, and 61.2\% within 10\,s (Figure~\ref{fig:mot-dlrm-stay}).
A page demoted within 2\,s serves only a few accesses from the fast tier, far too few to repay being unmapped, copied, and remapped twice.
NBT promotes pages that look hot without asking whether they will stay hot long enough to repay the migration; this is the \emph{cost-blindness} we identified in \S\ref{sec:intro}, and it keeps migration from converging.

\subsection{Capacity-induced Overflow Thrashing}
\label{sec:bg-overflow}
Overflow thrashing appears whenever the hot set exceeds the fast tier, even if the access pattern never changes.
We run Colloid's GUPS~\cite{vuppalapati2024colloid} with eight threads issuing 64\,B read-modify-write updates to a 64\,GiB working set, 90\% of them to a 24\,GiB hot set, 1.5$\times$ the 16\,GiB fast tier.
After 100\,s, the hot set moves to a disjoint 24\,GiB region of the working set and stays there for another 100\,s; this single phase change is the only time migration is needed.
Figure~\ref{fig:mot-overflow} shows the cumulative pages migrated by ARMS~\cite{yadalam2025arms}, PACT~\cite{hadian2026pact}, NBT~\cite{linux-numa-balancing}, and Colloid~\cite{vuppalapati2024colloid}.
Although the hot set does not move during the first 100\,s, every policy migrates pages at a roughly steady rate: by 100\,s, PACT has migrated 4.6\,M pages (17\,GiB, more than the entire fast tier) and the others about 2\,M.
The phase change merely raises this rate by two to four times.
\emph{Overflow thrashing alone thus migrates pages at a quarter to half the rate of moving the entire hot set, for no benefit}: the pages left in the slow tier are as hot as those in the fast tier.
\subsection{Bandwidth-induced Inversion Thrashing}
\label{sec:bg-inversion}
Inversion thrashing arises when bandwidth contention makes the fast tier no faster than the slow tier.
Among the systems we study, only Colloid migrates pages to resolve such tier inversion~\cite{vuppalapati2024colloid}, so we focus on it.
We run GUPS with eight threads on a 12\,GiB working set with a 4\,GiB hot set, and give the fast tier 15\,GiB, so the whole working set fits in either tier and every migration responds to tier latency rather than capacity.
At about 28\,s, an antagonist of 13 threads starts continuously reading and writing its own buffers in the fast tier.
\emph{We choose this intensity deliberately to expose inversion thrashing}: 13 is the smallest number of threads at which, without tiering, GUPS runs slower entirely in the fast tier than entirely in the slow tier, so the inversion is real but slight and the balance point lies close to the initial placement, where migration has the least to gain and thrashing is most likely.
The thread count is specific to our testbed; on other hardware, a different load reaches the same regime, and \S\ref{sec:eval-inversion} also evaluates stronger antagonists.
Figure~\ref{fig:mot-inversion} shows the result, with the latencies Colloid itself acts on, which it derives from each tier's queue occupancy and request rate at the CPU's caching and home agent~\cite{vuppalapati2024colloid}.
Once the antagonist starts, the fast tier's latency jumps by about $1.8\times$ to slightly above the slow tier's, and Colloid demotes 20--30\,K pages/s to move load off the fast tier.
By about 80\,s, the two tiers' latencies are balanced, staying within about 2\% of each other.
Colloid, however, never settles: for the remaining 220\,s, it keeps promoting and demoting about 12\,K pages/s in each direction, with no sign of converging.
\emph{These migrations cannot pay off.}
With the two tiers equally fast, moving a page between them barely changes its access latency, and indeed the fast tier's latency does not move.
GUPS ends up about 1\% slower under Colloid than with no tiering; by declining these migrations, \textsc{Noah} outperforms no tiering (\S\ref{sec:eval-inversion}).
\subsection{PEBS Sampling Noise}
\label{sec:bg-noise}
\begin{figure}[t]
    \centering
    \includegraphics{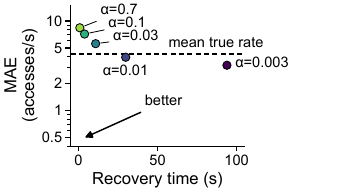}
    \caption{EWMA estimators on GUPS (PEBS period 400, 100\,ms epochs): MAE of the per-page access rate (accesses/s) over the whole run vs.\ time after the phase change until the error returns within 5\% of its level in the 10\,s before it. Dashed: mean true access rate. Lower left is better.}
    \label{fig:mot-noise}
\end{figure}
Tiered memory systems learn hotness from page-table access bits~\cite{maruf2022multiclock,park2019damon,nair2024telescope,ren2024mtm}, NUMA hint faults~\cite{linux-numa-balancing,kim2021autotiering}, or hardware event sampling with PEBS~\cite{intel-sdm,raybuck2021hemem,lee2023memtis}.
The first two see at most one access per page per scan, so many recent systems use PEBS~\cite{song2025hybridtier,yadalam2025arms,hadian2026pact}, yet PEBS samples each page so rarely that it misses hot pages as footprints grow~\cite{nair2024telescope}.
Noise-blindness stems from how few samples each page receives.
To quantify it, we record the PEBS samples of GUPS at a sampling period of 400, the default of PACT~\cite{hadian2026pact}, running a 64\,GiB working set with a 12\,GiB hot set entirely in the fast tier, so that no migration perturbs the access pattern; as in \S\ref{sec:bg-overflow}, the hot set moves once, at 100\,s.
We feed the samples to EWMA estimators that update each page's access rate every 100\,ms epoch; these also stand for cooling, since periodic halving is a coarse EWMA and Jenga's smooth cooling approximates a continuous one~\cite{kadekodi2025jenga}.
Because GUPS's access pattern is known, each page's true access rate follows from its thread's measured update rate and whether the page lies in the hot set.

Figure~\ref{fig:mot-noise} shows, for each EWMA weight $\alpha$, the mean absolute error (MAE) over all pages and the whole run against the time the error takes to recover after the phase change.
With $\alpha=0.7$ (time constant 0.08\,s), the error is twice the mean true access rate.
Only as slow as $\alpha=0.01$ (10\,s) does it fall below the mean rate, and then just to 91\%, taking about 30\,s to recover; even $\alpha=0.003$ (33\,s) still leaves 74\% and takes 94\,s.
Lowering $\alpha$ only trades recovery time for error, and no weight nears the lower left, where error is low and recovery fast: \emph{sampling noise is too large for any window that still tracks phase changes.} \S\ref{sec:eval-accuracy} shows that \textsc{Noah} keeps the error low while recovering quickly, and how the error varies over time and with page hotness.

\section{Design}
\textsc{Noah} solves the two root causes of thrashing separately: a hierarchical Gamma--Poisson model denoises each page's hotness (\S\ref{sec:design-denoise}), and a persistence-aware cost--benefit model decides whether migrating the page pays off (\S\ref{sec:design-cb}).
Both \emph{decide per page but calibrate each decision with the state of all pages, which makes decisions both accurate and prompt}.
They meet in one rule (\S\ref{sec:design-decision}), migrating a page once its expected benefit exceeds its cost, scaled by the current thrashing level; both forms of thrashing natively fail this rule, with no mechanism dedicated to either.

\subsection{Overview}
\begin{figure}[htbp]
    \centering
    \includegraphics[width=0.48\textwidth]{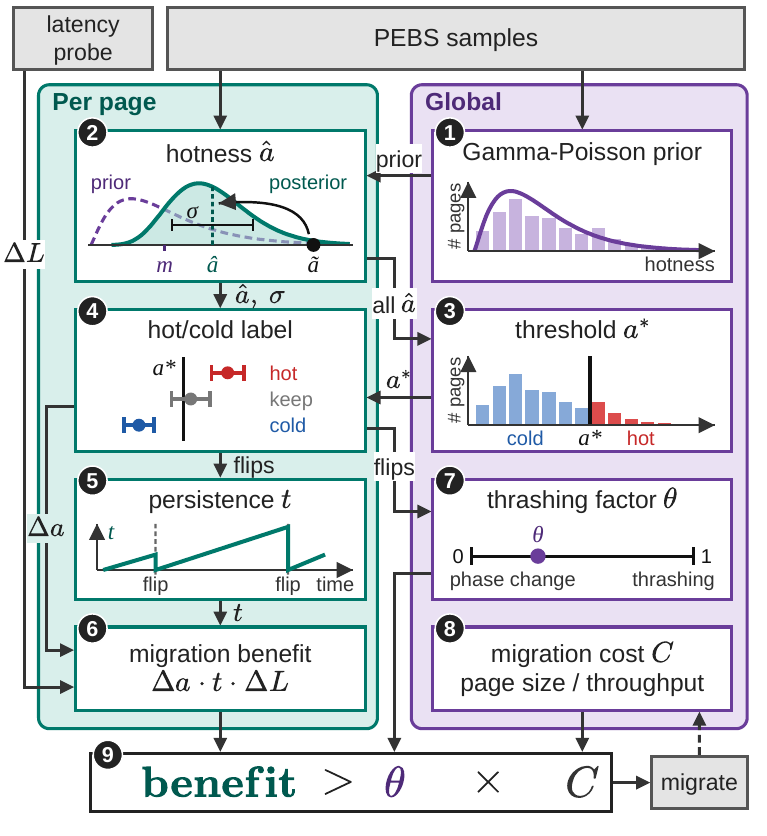}
    \caption{The overall architecture of \textsc{Noah}}
    \label{fig:overview}
\end{figure}
Figure~\ref{fig:overview} shows the architecture of \textsc{Noah}.
\textsc{Noah} takes two inputs, PEBS samples of memory accesses and a latency probe that measures the tiers' latency difference $\Delta L$.

\paragraph{Hotness.}
\step{1}~To learn how hotness is distributed over all pages, \textsc{Noah} fits a Gamma distribution to their sample counts.
\step{2}~To denoise each page, it combines this prior with the page's own samples; the posterior yields the calibrated hotness $\hat a_p$ and the remaining uncertainty $\sigma_p$.
\step{3}~To decide which pages belong in the faster tier, it sets the hot/cold threshold $a^*$ where the hottest pages fill that tier.
\step{4}~To label each page hot or cold without being misled by noise, it compares $\hat a_p$ with $a^*$ and flips the page's \emph{hot/cold label} only when $\hat a_p$ crosses $a^*$ by a margin scaled by $\sigma_p$.

\paragraph{Cost and benefit.}
\step{5}~To gauge how settled a page's state is, \textsc{Noah} tracks its persistence time $t$, the time since its hot/cold label last flipped.
\step{6}~To estimate the speedup from migrating the page, it computes the benefit $\Delta a \cdot t \cdot \Delta L$, where $\Delta a = |\hat a_p - a^*|$ is the page's hotness gap.
\step{7}~To tell thrashing from phase changes, it derives the thrashing factor $\theta$, the fraction of hot/cold labels that flip back too soon for a migration to have paid off: close to 1 under thrashing, and close to 0 after a phase change.
\step{8}~To know what a migration costs, it derives $C$, the time to migrate a page, from the throughput of previous migrations.

\paragraph{Decision.}
\step{9}~\textsc{Noah} migrates a page once its benefit exceeds $\theta \cdot C$, and their throughput in turn updates $C$.

\subsection[Hot/Cold Classification with Hierarchical Gamma–Poisson]{Hot/Cold Classification with\\ Hierarchical Gamma–Poisson}\label{sec:design-denoise}
PEBS records one in every $R$ memory events, so for each page $p$, \textsc{Noah} observes only its sample count $k_p$ over a window $T$, from which the raw estimate of the page's access rate is $\tilde a_p = R k_p/T$.
This estimate is very noisy: with $R=400$ and $T=3$\,s, a page accessed 100 times per second expects only 0.75 samples, so two equally hot pages may show 0 and 2 samples.
A single page has too few samples to resolve this, but \emph{all pages together have plenty, enough to reveal how much pages truly differ}.
\textsc{Noah} therefore \emph{calibrates each page's samples against the distribution of all pages}, using a Gamma--Poisson model, a standard Bayesian model for counts~\cite{gelman2013bda}, in three steps:
\begin{itemize}[leftmargin=*,nosep]
\item \emph{Likelihood: how noisy is one page's count?}
PEBS records each access independently with probability about $1/R$, so given the page's true hotness, its count is Poisson.
\item \emph{Prior: how is hotness spread over all pages?}
\textsc{Noah} fits a Gamma distribution to the counts of all pages (\step{1}); Gamma is the usual partner of the Poisson, as their product is again a Gamma, in closed form.
\item \emph{Posterior: what does a page's count say, given all pages?}
Combining the two, \textsc{Noah} takes each page's expected hotness given its count (\step{2}), which turns out to be a weighted average of the page's own estimate and the mean of all pages, weighted by how much pages truly differ.
\end{itemize}

\paragraph{Model.}
Formally, \textsc{Noah} assumes
\begin{equation}
a_p \sim \mathrm{Gamma}(\kappa,\beta), \qquad k_p \mid a_p \sim \mathrm{Poisson}(a_p T/R),
\label{eq:gp-model}
\end{equation}
where the shape $\kappa$ and rate $\beta$ capture the mean and spread of hotness, and, by conjugacy, the posterior is again a Gamma~\cite{gelman2013bda}.
Where one Gamma fits poorly, e.g., a few hot regions among many cold ones, the model is stacked (see below).

\paragraph{\protect\step{1}~Fitting the prior from all pages.}
The prior's parameters $\kappa$ and $\beta$ are the only unknowns, and \textsc{Noah} estimates them from the counts $k_p$ of all $N$ resident pages, including unsampled pages with $k_p = 0$, an approach known as empirical Bayes~\cite{robbins1956eb,morris1983peb,efron1975stein}.
Since $\mathrm{Gamma}(\kappa,\beta)$ has mean $m = \kappa/\beta$ and variance $v = \kappa/\beta^2$, it suffices to estimate the mean $m$ and variance $v$ of the true access rates over all pages, which give $\beta = m/v$ and $\kappa = m\beta$.
The mean follows directly from the mean count $\bar k$ over all pages: $m = R\bar k/T$.
For the variance, the law of total variance splits the variance of the counts across pages, $\mathrm{Var}(k)$, into two parts: the average Poisson noise within each page, which equals $\bar k$ because a Poisson count's variance equals its mean, and the variance of the pages' expected counts, $v\,(T/R)^2$.
Hence $v = (\mathrm{Var}(k) - \bar k)\,(R/T)^2$.
Intuitively, \emph{only the variance of the counts in excess of their mean reflects true differences between pages}; the rest is sampling noise.
If $\mathrm{Var}(k) \le \bar k$, the counts vary no more than noise alone would, so no page can be shown to be hotter than another, and every page gets the same hotness $m$.

\paragraph{\protect\step{2}~Calibrating each page.}
By conjugacy, page $p$'s posterior is $\mathrm{Gamma}(\kappa + k_p,\ \beta + T/R)$.
\textsc{Noah} takes the posterior mean as the calibrated hotness and the posterior standard deviation as its uncertainty:
\begin{equation}
\hat a_p = \mathrm{E}[a_p \mid k_p] = \frac{\kappa + k_p}{\beta + T/R}, \qquad \sigma_p = \frac{\sqrt{\kappa + k_p}}{\beta + T/R}.
\label{eq:gp-post}
\end{equation}
Eq.~\ref{eq:gp-post} can be rewritten as \emph{an interpolation between the page's raw estimate $\tilde a_p$ and the mean access rate $m$ of all pages}:
\begin{equation}
\hat a_p = w\,\tilde a_p + (1-w)\,m, \qquad w = \frac{T/R}{\beta + T/R}.
\label{eq:gp-interp}
\end{equation}
Calibration thus pulls each page's noisy estimate toward the mean of all pages, and rather than a hand-set smoothing weight, $w$ is derived from the distribution of all pages, and sets how far to trust each page's own evidence.
When hotness is spread evenly, $v$ is small and $\beta = m/v$ is large, so $w \to 0$ and every page gets nearly the same hotness regardless of its own samples; migrating between such pages would only chase noise.
When hotness is skewed, $\beta$ is small and $w \to 1$, so a page that looks hot is likely truly hot, and its own samples dominate.

\paragraph{Computation.}
Algorithm~\ref{alg:gp} shows the work per epoch.
Fitting the prior needs only $\sum k_p$ and $\sum k_p^2$, and calibrating a page then takes a few arithmetic operations.
\textsc{Noah} updates these sums as it processes each sample, and avoids visiting every page in every epoch (\S\ref{sec:design-impl}).

\begin{algorithm}[t]
\caption{Gamma--Poisson calibration in each epoch ($k_p$: sample count of page $p$ in the window $T$; $N$: number of resident pages; $R$: PEBS sampling period).}
\label{alg:gp}
\begin{algorithmic}[1]
\small
\State $S_1 \gets 0$;\ \ $S_2 \gets 0$
\For{each page $p$} \Comment{pass 1: gather sums}
  \State $S_1 \gets S_1 + k_p$;\ \ $S_2 \gets S_2 + k_p^2$
\EndFor
\State $\bar k \gets S_1/N$;\ \ $\mathrm{Var}(k) \gets S_2/N - \bar k^2$ \Comment{fit prior}
\State $m \gets R\bar k/T$;\ \ $v \gets (\mathrm{Var}(k) - \bar k)\,(R/T)^2$
\If{$v \le 0$} \State $\hat a_p \gets m$ for all pages; \Return \EndIf
\State $\beta \gets m/v$;\ \ $\kappa \gets m\beta$
\For{each page $p$} \Comment{pass 2: calibrate w/ posterior}
  \State $\hat a_p \gets (\kappa + k_p)/(\beta + T/R)$
  \State $\sigma_p \gets \sqrt{\kappa + k_p}/(\beta + T/R)$
\EndFor
\end{algorithmic}
\end{algorithm}

\paragraph{Hierarchical prior.}
Exploiting spatial locality, \textsc{Noah} applies the model at two levels: across 2\,MiB regions, whose counts pooled from 512 pages are approximately Poisson, and across the pages within each region, whose access rates follow a Gamma around the region's rate $a_r$.
The region's calibrated $\hat a_r$, far less noisy than any page's estimate, then serves as the prior mean of its pages, so each page is calibrated against its neighbors; further levels can be added the same way.

\paragraph{\protect\step{3}\,\protect\step{4}~Hot/cold labels.}
As in Memtis~\cite{lee2023memtis}, \textsc{Noah} builds a histogram of the calibrated hotness of all pages and sets the hot/cold threshold $a^*$ so that the pages above it just fill the faster tier; under tier inversion, the faster tier is the slow one.
A page is labeled hot if $\hat a_p$ lies above $a^*$ and cold otherwise, but its label flips only when $\hat a_p$ crosses $a^*$ by a hysteresis margin of $z\sigma_p$ (we use $z = 2$).
A page whose hotness lies within its own uncertainty of the threshold thus keeps its label, so sampling noise cannot flip it.
Memtis similarly spares pages just below its hot threshold, its \emph{warm} pages, from demotion, but with a fixed band~\cite{lee2023memtis}; the margin of \textsc{Noah} is wide for pages with few samples and narrow for pages with many.

\subsection{Hot/Cold Persistence-aware Cost–benefit Model}\label{sec:design-cb}
A page's hot/cold label tells which tier it belongs in, but not whether moving it there pays off, which depends on how long the page will keep its state.
Since no one knows this in advance and past behavior does not reliably predict it, \textsc{Noah} waits for evidence: it migrates a page once how long its current state has lasted justifies the cost.

\paragraph{\protect\step{5}~Persistence time.}
For each page, \textsc{Noah} tracks its persistence time $t_p$, the time since the page's label last flipped.
$t_p$ restarts only when the label flips, including when the faster tier changes and the page's label with it; migrating the page does not reset it.
Near the threshold under thrashing, labels flip often and $t_p$ stays short; after a phase change, the pages that changed state keep it, and $t_p$ grows steadily.

\paragraph{\protect\step{6}~Benefit.}
Rather than predicting how long a page will keep its state, \textsc{Noah} weighs how long it already has: the page's \emph{benefit}, the time a migration made at its last flip would have saved by now, is
\begin{equation}
B_p = \Delta a_p \cdot t_p \cdot \Delta L,
\label{eq:benefit}
\end{equation}
where $\Delta a_p = |\hat a_p - a^*|$ is the gap between the page's denoised hotness (\S\ref{sec:design-denoise}) and the threshold, and $\Delta L$ is the latency difference between the tiers.
The gap, rather than $\hat a_p$ itself, measures the gain because a page entering a full tier displaces a page near the threshold; if the faster tier is not yet full, nothing is displaced, $a^* = 0$, and the gap is the page's whole hotness.
Each extra access per second served faster saves $\Delta L$, so $B_p$ is a time, directly comparable with the migration cost.

\paragraph{\protect\step{8}~Measured cost and latency.}
The cost $C$ is the time to migrate a page.
Since copying takes only a small fraction of migration time in Linux, most of which goes to kernel memory management and synchronization~\cite{yan2019nimble}, \textsc{Noah} measures $C$ rather than modeling it: it divides the page size by the throughput of recent migrations, per direction, and covers both moves when a promotion requires a demotion.
Likewise, it measures $\Delta L$ by chasing pointers in each tier, capturing the loaded latency without a latency model.

\paragraph{\protect\step{7}~Thrashing factor.}
Once $B_p$ exceeds $C$, the page's state has already lasted long enough that a migration made at its flip would have paid off, so the page is evidently not thrashing.
Requiring this much evidence of every page, however, would delay every migration after a phase change until the pages break even.
\textsc{Noah} instead scales the cost by a global thrashing factor $\theta \in [0,1]$ and migrates a page once $B_p > \theta \cdot C$ (\S\ref{sec:design-decision}).
$\theta$ is learned from the recent flips of all pages: \emph{when most flips have persisted, as after a phase change, little evidence suffices; when most have reverted, as under thrashing, the full cost must be covered}.

To learn $\theta$, \textsc{Noah} also tracks the benefit each page has actually \emph{realized} since its label last flipped, $B^{\mathrm{r}}_p$: in every epoch, it adds that epoch's $\Delta a_p \cdot \Delta L$ times the epoch's length.
If $B^{\mathrm{r}}_p$ reaches $C$ before the next flip, the flip is \emph{paid}; if the label flips back first, it is \emph{wasted}.
Over recent flips,
\begin{equation}
\theta = \frac{\text{wasted}}{\text{paid} + \text{wasted}},
\label{eq:theta}
\end{equation}
the recent probability that a flip reverts before a migration could repay its cost.
Counting every flip, migrated or not, makes $\theta$ measure how stable labels are rather than how well \textsc{Noah}'s own migrations did, avoiding a feedback loop, and forgetting flips by count rather than by time keeps $\theta$ steady through quiet periods.
As Algorithm~\ref{alg:cb} shows, \emph{$\theta$ needs no separate computation}: paid and wasted are updated in the same step as each page's label and persistence time.

\begin{algorithm}[t]
\caption{Persistence, benefit, and thrashing factor in each epoch ($\Delta t$: epoch length; \textit{paid}, \textit{wasted}: global flip counts).}
\label{alg:cb}
\begin{algorithmic}[1]
\small
\For{each page $p$}
  \State $\ell \gets$ label of $p$ from $\hat a_p$, $a^*$, and margin $z\sigma_p$
  \If{$\ell \ne \ell_p$} \Comment{label flips}
    \If{flip of $p$ not yet paid} \State $\mathit{wasted} \gets \mathit{wasted} + 1$ \EndIf
    \State $\ell_p \gets \ell$;\ \ $t_p \gets 0$;\ \ $B^{\mathrm{r}}_p \gets 0$
  \Else
    \State $t_p \gets t_p + \Delta t$;\ \ $B^{\mathrm{r}}_p \gets B^{\mathrm{r}}_p + \Delta a_p \cdot \Delta L \cdot \Delta t$
    \If{not yet paid and $B^{\mathrm{r}}_p \ge C$} \State $\mathit{paid} \gets \mathit{paid} + 1$ \EndIf
  \EndIf
  \State $B_p \gets \Delta a_p \cdot t_p \cdot \Delta L$ \Comment{Eq.~\ref{eq:benefit}}
\EndFor
\State decay \textit{paid} and \textit{wasted} by the number of flips
\State $\theta \gets \mathit{wasted} / (\mathit{paid} + \mathit{wasted})$
\end{algorithmic}
\end{algorithm}

Thus, each page's own persistence supplies the evidence, and all pages' recent flips set how much evidence suffices.

\subsection{Migration Decision}\label{sec:design-decision}
\step{9}~\textbf{\textsc{Noah} migrates a page to the tier its label indicates once}
\begin{equation}
\underbrace{\Delta a_p \cdot t_p \cdot \Delta L}_{\text{benefit } B_p} \;>\; \theta \cdot C .
\label{eq:decision}
\end{equation}
There is no other gate: no rate limit, no phase-change detector, and no separate mode for thrashing.

\paragraph{Selecting pages.}
In each epoch, \textsc{Noah} takes the pages in the wrong tier that satisfy Eq.~\ref{eq:decision}, hottest first, and moves them into free space or swaps them with the coldest pages labeled cold, in the reverse direction under tier inversion.
It plans only what the measured migration throughput can move within the epoch, not a tuned rate limit, and separate migration threads move the pages in the background and report the throughput from which $C$ is updated.

\paragraph{How the two forms of thrashing are stopped.}
Because Eq.~\ref{eq:decision} multiplies $\Delta a_p$, $t_p$, and $\Delta L$, \emph{each form of thrashing drives a different factor toward zero, with no dedicated mechanism}.
\begin{itemize}
\item \emph{Overflow thrashing.}
The pages competing for the fast tier are about equally hot, so after denoising, those near the threshold have a small $\Delta a_p$, and the hysteresis margin keeps most of their labels from flipping.
Pages whose labels do flip soon revert, before $t_p$ grows, so their benefit stays below the cost, and because these flips revert, $\theta$ rises and raises the bar further.
Migration thus stops instead of cycling pages through the fast tier.
\item \emph{Inversion thrashing.}
As \textsc{Noah} demotes hot pages and the contention eases, $\Delta L$ shrinks toward the balance point, and since every page's benefit uses the current $\Delta L$, all benefits shrink with it, however long the pages have persisted.
Near balance, $\Delta L$ keeps fluctuating; a cost-blind policy such as Colloid reacts to every fluctuation, and its migrations perturb $\Delta L$ further, while a fixed $\Delta L$ threshold merely moves the balance point.
In \textsc{Noah}, the cost acts as the gap: \emph{a small $\Delta L$ yields a benefit below $\theta \cdot C$, so fluctuations near balance trigger migration only if they last or grow enough to repay it}.
\item \emph{Phase change.}
Pages that become hot or cold stay that way, so their $t_p$ grows, and being truly hot or cold, they have a large $\Delta a_p$; their benefit soon exceeds the cost.
Since their flips persist, $\theta$ falls, lowering the bar for the rest of the new phase, so \textsc{Noah} migrates them promptly.
\end{itemize}
When a phase change coincides with overflow thrashing, $t_p$ separates the two: new hot pages persist and are migrated, while pages at the overflow boundary keep flipping.
When it coincides with inversion thrashing, migration gains nothing in either direction, so even new-phase pages stay until $\Delta L$ grows.

\subsection{Efficient Implementation}\label{sec:design-impl}
Algorithms~\ref{alg:gp} and~\ref{alg:cb} are written as passes over all pages for clarity; \textsc{Noah} neither keeps state for every page nor visits every page in every epoch.

\paragraph{Memory.}
\textsc{Noah} tracks only the pages PEBS has sampled, plus a bounded number of never-sampled fast-tier pages, the best demotion victims, which a background scanner finds by walking the process's page table; unsampled pages enter the prior only through the page count $N$.
Each entry takes 24\,bytes, or about 13 in the kernel, where the address and node come with the \texttt{struct page}, and entries whose counts have decayed away are evicted, so \emph{memory grows with the tracked pages, not with the footprint}.

\paragraph{Time.}
Because all counts decay by the same factor, \textsc{Noah} keeps $\sum k_p$ and $\sum k_p^2$ as running sums, scaled once per epoch and adjusted on each sample, and decays a page's own count only when the page is next visited; fitting the prior thus needs no scan.
Each epoch visits only three groups of pages: those sampled since the last epoch; the top-ranked candidates of the last epoch that were not migrated, so that they are retried promptly; and a portion of the table, scanned round-robin so that the whole table is covered once per \emph{rescan period} (1\,s by default).
Since the hash table orders pages independently of hotness, this portion is a random sample that also yields the histogram for $a^*$, and only the top candidates that fit the epoch's migration budget are picked by quickselect and sorted.
The work per epoch thus grows with the new samples and, through the scanned portion, with the tracked pages, but not with the footprint.
The price is that an unsampled page's label flip may be noticed up to one rescan period late, except when the faster tier changes, which triggers a full scan.

\section{Implementation}
\label{sec:impl}
We implement \textsc{Noah} as a user-level daemon in about 3,600 lines of C that attaches to the target processes, so that it runs on the same kernel as every baseline and differences in results reflect the policies rather than kernel versions.
It needs only PEBS samples, a latency probe, and page migration, all of which the kernel also has, so \textsc{Noah} could equally be built into the kernel, keeping its per-page state alongside the \texttt{struct page} (\S\ref{sec:design-impl}).

\paragraph{Sampling and probing.}
A sampler thread configures PEBS~\cite{intel-sdm} through \texttt{perf\_event\_open} on L3-missing loads (\texttt{MEM\_LOAD\_RETIRED.L3\_MISS}) with physical addresses, drains the per-CPU buffers every 10\,ms, and maps each sample to its page and tier.
A probe thread measures $\Delta L$ by chasing pointers alternately in each tier, every 5\,ms.

\paragraph{Migration.}
Worker threads migrate pages with \texttt{move\_pages} in batches of up to 1,024 pages, and the time of each batch yields the throughput from which $C$ is derived.
A transparent huge page is tracked and migrated as one 2\,MiB unit.

\paragraph{Decayed sample counts.}
\textsc{Noah} keeps one decayed count per page rather than a sliding window, $n_p = \sum_i d^{\,i} k_{p,i}$, where $k_{p,i}$ is the page's samples $i$ epochs ago.
Its mean is $a_p E_1/R$ but its variance $a_p E_2/R$, with global factors $E_1 = \sum_i d^{\,i}\Delta t$ and $E_2 = \sum_i d^{\,2i}\Delta t$; rescaling it to $k_p = n_p E_1/E_2$ and the window to $T = E_1^2/E_2$ makes both $a_p T/R$, as for a Poisson count, so the model of \S\ref{sec:design-denoise} applies unchanged.

\paragraph{Orthogonal optimizations.}
\textsc{Noah} decides \emph{whether} to migrate a page; it does not reduce the cost of a migration itself, change how a page's importance is measured, or choose which objects share a page.
Techniques that do are thus orthogonal: Nimble's parallel migration~\cite{yan2019nimble} and Nomad's page shadowing~\cite{xiang2024nomad} make migration cheaper, PACT's and Alto's MLP-aware metrics~\cite{hadian2026pact,liu2025beyond} refine importance, and Jenga's allocator~\cite{kadekodi2025jenga} co-locates objects likely to be hot together. Apart from calling \texttt{move\_pages} from several threads, we use none of them, so that the gains come from the policy alone.


\section{Evaluation}
\label{sec:eval}
We evaluate how accurately and promptly \textsc{Noah} estimates hotness (\S\ref{sec:eval-accuracy}), whether it avoids both forms of thrashing while reacting to phase changes (\S\ref{sec:eval-overflow}, \S\ref{sec:eval-inversion}), how it performs across fast-tier sizes and on real applications (\S\ref{sec:eval-ratio}, \S\ref{sec:eval-apps}), and what its parts contribute and cost (\S\ref{sec:eval-ablation}).

\subsection{Experimental Setup}
\label{sec:setup}

\paragraph{Testbed.}
The slow tier is the second socket's memory (Table~\ref{tab:testbed}), a separate NUMA node like CXL memory, with 91\,ns ($2.1\times$) of extra latency, within the 50--170\,ns that CXL adds~\cite{maruf2023tpp,sun2025m5}, and cross-socket bandwidth, which CXL over PCIe~5.0 is expected to match~\cite{maruf2023tpp}.
\textsc{Noah} takes no latency or bandwidth parameters, but measures each tier's latency with its probe and the migration cost from its own migrations (\S\ref{sec:impl}), so on a CXL device it acts on that device's latency and bandwidth.
Each workload runs eight threads pinned to node~0.
We lock the rest of node~0 so that the fast tier holds one fifth of the footprint (fast:slow $=1{:}4$, a common ratio in prior evaluations~\cite{maruf2023tpp,song2025hybridtier}), small enough for thrashing to arise, unless stated otherwise; GUPS sizes are given per experiment.

\begin{table}[t]
\centering
\small
\caption{Testbed. Idle latency and read bandwidth from node~0 (Intel MLC~\cite{intel-mlc}).}
\label{tab:testbed}
\begin{tabular}{@{}ll@{}}
\toprule
CPU & 2$\times$ Xeon Gold 6252N, 24 cores per socket \\
Fast tier & node 0 DRAM: 377\,GiB, 85.5\,ns, 109.6\,GB/s \\
Slow tier & node 1 DRAM: 382\,GiB, 176.5\,ns, 29.3\,GB/s \\
OS & Linux 6.3 with Colloid's patches~\cite{vuppalapati2024colloid}, no swap \\
\bottomrule
\end{tabular}
\end{table}

\paragraph{Workloads.}
\emph{GUPS}~\cite{vuppalapati2024colloid} issues 64\,B read-modify-write updates, 90\% of them to a hot set that we size and move.
\emph{GAPBS}~\cite{beamer2015gapbs} runs betweenness centrality~\cite{brandes2001bc} on kron~\cite{murphy2010graph500} ($2^{27}$ vertices, degree 16), twitter~\cite{kwak2010twitter}, and friendster~\cite{yang2012friendster} (19.5, 13.1, and 16.9\,GiB).
\emph{CacheLib}~\cite{berg2020cachelib} runs CacheBench's four social-graph cache configurations, \texttt{graph\_cache\_\{leader,\allowbreak follower\}\_\allowbreak\{fbobj,assocs\}} (16.9--29.3\,GiB).
\emph{DLRM}~\cite{naumov2019dlrm} runs inference (19.4\,GiB) with 90\% of lookups to a hot set of scattered 64\,KiB chunks holding 10\% of the rows (h10, fits the fast tier), 40\% (h40, twice the fast tier), or 10\% that moves twice (shift).
Footprints are peak RSS under all fast; we report throughput for GUPS and the time of the measured phase for the others.

\paragraph{Baselines.}
\emph{All fast} and \emph{all slow} place all memory on one tier, and \emph{no tiering} fills the fast tier first and never migrates.
\emph{NBT}~\cite{linux-numa-balancing} is the tiering mode of mainline Linux, and \emph{Colloid}~\cite{vuppalapati2024colloid} the authors' implementation on NBT.
\emph{PACT}~\cite{hadian2026pact} runs the authors' code, with its demotion margin raised from 0 to 8\,GiB, without which its demotion stops for good after a phase change.
\emph{ARMS}~\cite{yadalam2025arms} manages memory itself in a user-level library that maps each tier as a DAX file; for a fair comparison on the same kernel, we reimplement its policy as a user-level daemon that migrates pages with \texttt{move\_pages}, keeping its 2\,MiB tracking granularity and its batched migration on eight threads, and using the parameters of its paper or, where it gives none, of the authors' code.
We do not compare with Jenga~\cite{kadekodi2025jenga}: its smooth cooling is an EWMA, which \S\ref{sec:bg-noise} and \S\ref{sec:eval-accuracy} evaluate, its allocator is orthogonal to \textsc{Noah} (\S\ref{sec:impl}), and its code is a modified Linux 5.15 kernel rather than the 6.3 kernel that all other systems share.
\textsc{Noah} uses $R = 400$ (PACT's default), 100\,ms epochs, a 3\,s decay window, $z = 2$, a 1\,s rescan period, and four migration threads; it and ARMS keep 128\,MiB of the fast tier free so that allocations do not wake kswapd.

\paragraph{Wasted migrations.}
We record every page migration from the kernel tracepoint \texttt{migrate:\allowbreak remove\_migration\_pte}, which fires alike for \texttt{move\_pages}, NUMA hint faults, and reclaim demotion, and report the fraction of promoted pages that are moved back to the slow tier within 10\,s.

\subsection{Hierarchical Gamma–Poisson Accuracy}
\label{sec:eval-accuracy}

\begin{figure*}[t]
    \centering
    \includegraphics{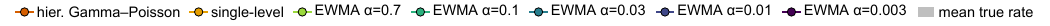}\\[2pt]
    \begin{subfigure}[b]{1.55in}
        \includegraphics{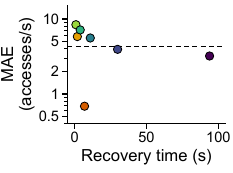}
        \caption{MAE vs.\ recovery time (s), all pages.}
        \label{fig:acc-tradeoff}
    \end{subfigure}\hfill
    \begin{subfigure}[b]{1.85in}
        \includegraphics{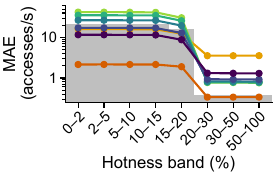}
        \caption{MAE by hotness band.}
        \label{fig:acc-bands}
    \end{subfigure}\hfill
    \begin{subfigure}[b]{3.4in}
        \includegraphics{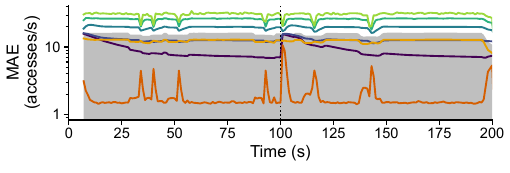}
        \caption{MAE over time, 15--20\% band (around the hot/cold threshold); the hot set moves at the dotted line.}
        \label{fig:acc-time}
    \end{subfigure}
    \caption{Hotness estimation error on GUPS, as in Figure~\ref{fig:mot-noise}. Bands rank pages by true access rate; the hot set covers the hottest 19\%. Dashed line and shading: the mean true access rate.}
    \label{fig:acc}
\end{figure*}

We repeat the experiment of \S\ref{sec:bg-noise} on the same PEBS samples and true access rates, adding \textsc{Noah}'s hierarchical Gamma--Poisson estimator and, to isolate the hierarchy, a single-level Gamma--Poisson.
To see how the error depends on hotness, we also group pages into bands by their true access rate: since the hot set is 19\% of the working set, the bands up to 15\% are hot, those beyond 20\% are cold, and the 15--20\% band straddles the boundary.
We report the MAE, as a misestimated page costs about one wasted migration however large its error, rather than misclassified pages, which would also depend on each policy's labeling.

\paragraph{Escaping the tradeoff.}
\emph{Denoising across pages removes most of the noise without waiting} (Figure~\ref{fig:acc-tradeoff}).
Every EWMA trades error for recovery time, but the hierarchical Gamma--Poisson leaves an error of only 16\% of the mean true rate and recovers in 7\,s; the EWMA closest in error, with $\alpha=0.003$, leaves 74\% and takes 94\,s.

\paragraph{Across hotness.}
The advantage holds in every band (Figure~\ref{fig:acc-bands}).
On hot pages, the error is 10\% of their true rate, against at least 54\% for any EWMA; on cold pages, which PEBS rarely samples, it is 0.34\,accesses/s, less than half of any EWMA's and far below the gap to the hot pages.
The hierarchy is essential.
A single-level Gamma--Poisson fits one prior to a mixture of hot and cold pages, which pulls hot pages down and cold pages up, leaving errors of 74\% on hot pages and nine times the true rate on cold pages, worse than every EWMA.
Fitting each page's prior to its own region instead splits this mixture and cuts the error by $7\times$ on hot pages and $10\times$ on cold pages.

\paragraph{Over time.}
\emph{Around the hot/cold threshold, where noise decides which pages flip, the error stays low and recovers within seconds} (Figure~\ref{fig:acc-time}).
There, \textsc{Noah}'s error stays at about 12\% of the band's mean rate apart from brief spikes, and after the phase change it recovers within 5\,s, whereas the slowest EWMA, whose error over the run is $4.6\times$ higher, takes 77\,s.
\subsection{Overflow Thrashing and Phase Change}
\label{sec:eval-overflow}

\begin{figure}[t]
    \centering
    \includegraphics{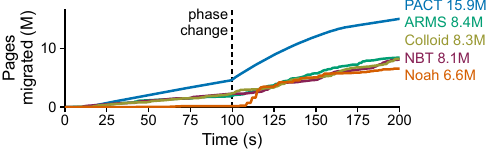}
    \caption{The GUPS experiment of Figure~\ref{fig:mot-overflow} with \textsc{Noah}: cumulative pages migrated.}
    \label{fig:eval-overflow}
\end{figure}

We rerun the overflow experiment of \S\ref{sec:bg-overflow}, a 24\,GiB hot set over a 16\,GiB fast tier that moves once at 100\,s (Figure~\ref{fig:eval-overflow}).

\paragraph{Before the phase change.}
\emph{\textsc{Noah} leaves the overflowing fast tier as it is.}
In the first 100\,s, it migrates 0.17\,M pages, $11$--$27\times$ fewer than the other systems (1.8--4.6\,M): pages near the threshold flip back before their migration pays off, while the others keep swapping pages as hot as those they replace.

\paragraph{After the phase change.}
\emph{Once the hot set moves, \textsc{Noah} migrates as promptly as the most aggressive baseline.}
The new hot pages stay hot long enough to pay off, and \textsc{Noah} migrates 3.3\,M pages within 20\,s of the phase change, as many as PACT and $2$--$5\times$ as many as ARMS, NBT, and Colloid.
Over the whole run, it migrates 6.6\,M pages against 8.1--15.9\,M, and only 126 of its 2.8\,M promoted pages return to the slow tier within 10\,s, against 11.2--15.5\% for PACT, NBT, and Colloid.

\subsection{Inversion Thrashing}
\label{sec:eval-inversion}

\begin{figure}[t]
    \centering
    \includegraphics{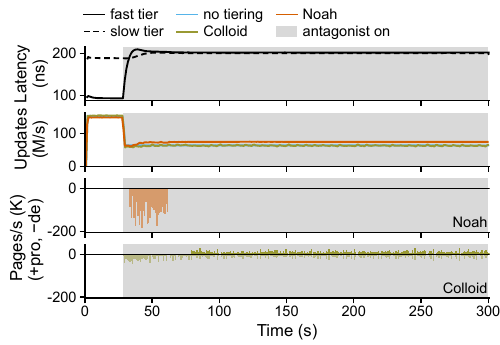}
    \caption{The GUPS inversion experiment of Figure~\ref{fig:mot-inversion} (gray: antagonist on). From top: tier latencies measured by \textsc{Noah}'s probe in its run; GUPS throughput; pages promoted (positive) and demoted (negative) per second by \textsc{Noah} and by Colloid, on one scale.}
    \label{fig:eval-inversion}
\end{figure}

\begin{table}[t]
\centering
\small
\caption{Inversion with 13--24-thread antagonists: performance vs.\ no tiering while the antagonist runs (\%; positive: faster; bc-kron: its measured phase).}
\label{tab:eval-inversion}
\setlength{\tabcolsep}{4.5pt}
\begin{tabular}{@{}llrrrrr@{}}
\toprule
 & & \multicolumn{5}{c}{Antagonist threads} \\
\cmidrule(l){3-7}
Workload & Policy & 13 & 15 & 18 & 21 & 24 \\
\midrule
GUPS & \textsc{Noah} & $+15.8$ & $+17.8$ & $+34.2$ & $+53.7$ & $+77.1$ \\
 & Colloid & $-1.3$ & $+14.4$ & $+28.5$ & $+45.9$ & $+66.2$ \\
\midrule
bc-kron & \textsc{Noah} & $+3.2$ & $+10.5$ & $+21.5$ & $+41.0$ & $+63.6$ \\
 & Colloid & $-3.3$ & $+5.8$ & $+10.1$ & $+14.1$ & $+24.4$ \\
\midrule
CacheLib & \textsc{Noah} & $+4.5$ & $+7.0$ & $+15.5$ & $+21.3$ & $+31.7$ \\
 & Colloid & $-4.3$ & $-1.3$ & $+2.8$ & $+3.7$ & $+9.5$ \\
\bottomrule
\end{tabular}
\end{table}

We rerun the inversion experiment of \S\ref{sec:bg-inversion} (Figure~\ref{fig:eval-inversion}).
\emph{\textsc{Noah} settles at the balance point, whereas Colloid never does.}
As in \S\ref{sec:bg-inversion}, Colloid promotes 2.6\,M and demotes 3.7\,M pages until the end of the run.
\textsc{Noah} starts demoting within 5\,s of the antagonist's start, demotes 3.4\,M pages in a single batch, and from 62\,s on migrates virtually nothing.
While the antagonist runs, GUPS achieves 74.8\,M updates/s under \textsc{Noah}, 16\% more than with no tiering (64.7\,M) and 17\% more than under Colloid (63.8\,M), which gains nothing over no tiering from its migrations.

\textsc{Noah} stops because each demotion shrinks $\Delta L$, and with it every page's benefit.
The hottest pages repay the cost first and are demoted first, bringing GUPS to its final throughput within about 20\,s; once $\Delta L$ has shrunk to near zero, no remaining page's benefit exceeds $\theta \cdot C$, and both tiers stay at about 200\,ns.

\emph{On real workloads, too, \textsc{Noah} runs faster than no tiering, whereas Colloid runs slower} (Table~\ref{tab:eval-inversion}, bc-kron and \texttt{graph\_cache\_leader\_fbobj} of CacheLib).
On bc-kron, whose phases keep moving the balance point, \textsc{Noah} migrates in bursts throughout the run, more pages than Colloid (14.4 vs.\ 8.5\,M), but mostly demotions (10.7\,M) that keep load off the fast tier, and runs 6.7\% faster.
On CacheLib, it migrates more (8.4 vs.\ 2.7\,M), but all within about 85\,s of the antagonist's start, and then stops, whereas Colloid keeps migrating to the end.

\emph{\textsc{Noah} stays ahead as the inversion grows.}
Stronger antagonists help Colloid, as expected: they move the balance point away from the initial placement, so migration has more to gain and inversion thrashing subsides; from 15 threads on, Colloid no longer migrates back and forth, promoting almost nothing.
\textsc{Noah}'s lead over Colloid thus narrows to 3.0--6.6\% on GUPS, but never vanishes, and stays at 4.4--32\% on bc-kron and 8.4--20\% on CacheLib, where \textsc{Noah} demotes more pages (8.3--13.7 vs.\ 5.1--8.6\,M).

\subsection{Fast-tier Size}
\label{sec:eval-ratio}

\begin{figure}[t]
    \centering
    \includegraphics{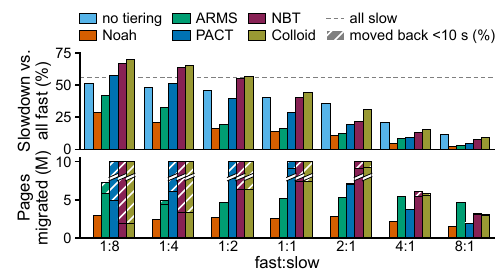}
    \caption{CacheLib (\texttt{graph\_cache\_leader\_fbobj}) across fast:slow ratios. Top: slowdown relative to all fast. Bottom: pages migrated, hatched: promoted pages moved back within 10\,s. Bars beyond 10\,M are broken.}
    \label{fig:eval-ratio}
\end{figure}

We vary fast:slow from 1:8 to 8:1 on CacheLib's \texttt{graph\_cache\_leader\_fbobj}, the least skewed of the four configurations: half of its accesses go to 22\% of its keys, against 0.07--7.6\% for the others, so its hot set is a large share of the footprint (Figure~\ref{fig:eval-ratio}).

\paragraph{Performance.}
\textsc{Noah} is the fastest at every size, 9--25\% faster than no tiering.
Its lead over the best baseline, ARMS, depends on how much thrashing there is to avoid.
With a small fast tier, the baselines thrash heavily, and \textsc{Noah} leads by 9.4\% at 1:4 and 10.0\% at 1:8.
As the fast tier grows, more of the hot set fits and thrashing subsides, so the lead narrows to 1--3\% from 1:2 to 8:1, but never vanishes.
The other baselines lose more to thrashing than they gain from tiering once the fast tier is small: from 1:8 to 1:2, NBT and Colloid run slower than no tiering, and at 1:8 and 1:4 even slower than all slow, as does PACT at 1:8.
Without contention, Colloid behaves like NBT, on which it builds~\cite{vuppalapati2024colloid}.

\paragraph{Migrations.}
\emph{The more of its migrations a policy wastes, the slower it runs.}
From 1:8 to 1:2, the policies rank the same by the fraction of promoted pages moved back to the slow tier within 10\,s as by slowdown: at 1:8, this fraction is 0.09\% for \textsc{Noah}, 20\% for ARMS, 51\% for PACT, and 80\% for NBT and Colloid.
\textsc{Noah}'s fraction stays below 0.1\% at every size, and it migrates 1.5--3.0\,M pages throughout, whereas the others migrate more as the fast tier shrinks: from 8:1 to 1:8, PACT's migrations grow from 2.0\,M to 30\,M pages and NBT's from 3.2\,M to 42\,M, 10--14$\times$ more than \textsc{Noah}'s at 1:8.
With a larger fast tier, almost none of ARMS's promoted pages return; it still migrates 1.9--3.0$\times$ as many pages as \textsc{Noah}, at a cost of only 1--3\%, suggesting that their benefit is close to their cost.
PACT migrates fewer pages than ARMS at 4:1 and 8:1 yet runs slower, as 2--4\% of its promotions return within 60\,s.

\subsection{Real Applications}
\label{sec:eval-apps}

\begin{figure*}[t]
    \centering
    \includegraphics{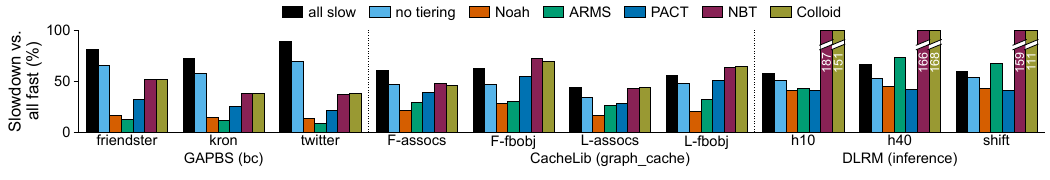}
    \caption{Real applications at fast:slow $=1{:}4$: slowdown relative to all fast. F/L: follower/leader. Bars beyond 100\% are broken, with their values inside.}
    \label{fig:eval-apps}
\end{figure*}

We run GAPBS, CacheLib, and DLRM with the fast tier holding one fifth of each footprint (Figure~\ref{fig:eval-apps}).
\textbf{\textsc{Noah} is the only system faster than no tiering on every workload}, by 5--50\%, and it is never more than 5\% behind the fastest system.
NBT and Colloid run slower than no tiering on seven and six of the ten workloads, and PACT and ARMS on two each.

\paragraph{CacheLib.}
\emph{Where the baselines thrash the most, \textsc{Noah} gains the most.}
On all four configurations, \textsc{Noah} is the fastest, 1.7--9.4\% faster than the best baseline, ARMS, and 14--23\% faster than no tiering.
It migrates 1.4--2.5\,M pages, 1.2--3.6$\times$ fewer than ARMS and 4--19$\times$ fewer than PACT, NBT, and Colloid, and at most 2.7\% of the pages it promotes return to the slow tier within 10\,s, against 4.7--12\% for ARMS, 34--41\% for PACT, and 46--67\% for NBT and Colloid.

\paragraph{GAPBS.}
\emph{When a baseline avoids thrashing, \textsc{Noah} stays close to it.}
On bc, ARMS migrates as few pages as \textsc{Noah} (0.1--0.8\,M per iteration), and few of either's return within 10\,s (1--4\%); ARMS is 2.6--4.5\% faster, about \textsc{Noah}'s own overhead on bc-kron (4.4\%, \S\ref{sec:eval-overhead}), and it migrates in Nimble-style batches on eight threads, which its authors credit with about 2\% on graph workloads~\cite{yadalam2025arms,yan2019nimble} and \textsc{Noah} could adopt (\S\ref{sec:impl}).
The other baselines thrash: PACT, NBT, and Colloid migrate 5--33$\times$ as many pages as \textsc{Noah}, 39--74\% of which return within 10\,s, and run 7--30\% slower than \textsc{Noah}.

\paragraph{DLRM.}
\emph{With a hot set that fits, there is little thrashing to avoid, and \textsc{Noah}, PACT, and ARMS are within 1\% of one another} (h10), 6--7\% faster than no tiering.
NBT and Colloid nevertheless migrate 47--48\,M pages and run 78--103\% slower than \textsc{Noah}.
When the hot set overflows the fast tier (h40) or moves (shift), \textsc{Noah} stays 5--7\% faster than no tiering and within 2\% of PACT, while migrating 7--11$\times$ fewer pages than PACT and ARMS.
ARMS, in contrast, runs 9--14\% slower than no tiering, and 17--19\% slower than \textsc{Noah}, although few of its migrations return.
Two causes compound (\S\ref{sec:eval-ablation}).
First, ARMS samples one PEBS event in 10007, against 400 for PACT and \textsc{Noah}; on h40, whose hot set spreads the lookups over four times as many rows, each hot page is then rarely sampled, and at this period \textsc{Noah} also runs slower than no tiering.
Second, ARMS tracks hotness per 2\,MiB region~\cite{yadalam2025arms}, but the hot chunks are scattered, so every region mixes hot and cold rows; on shift, \textsc{Noah} loses nothing at ARMS's period, whereas ARMS remains slower than no tiering even with \textsc{Noah}'s estimator.
\subsection{Ablation and Overhead}
\label{sec:eval-ablation}

\begin{table}[t]
\centering
\small
\setlength{\tabcolsep}{2pt}
\caption{Ablation at fast:slow $=1{:}4$ (GUPS: \S\ref{sec:eval-overflow}). Perf.: slowdown vs.\ \textsc{Noah} (\%; GUPS: time per update). Pages migrated (M); for GUPS, before and within 20\,s after the phase change.}
\label{tab:ablation}
\begin{tabular}{@{}lrrrrrrr@{}}
\toprule
 & \multicolumn{3}{c}{GUPS} & \multicolumn{2}{c}{CacheLib} & \multicolumn{2}{c}{bc-kron} \\
\cmidrule(lr){2-4}\cmidrule(lr){5-6}\cmidrule(l){7-8}
Variant & Perf. & Before & After & Perf. & Pages & Perf. & Pages \\
\midrule
\textsc{Noah} & -- & 0.17 & 3.3 & -- & 2.5 & -- & 3.1 \\
\midrule
Raw counts & $+6.4$ & 12.2 & 3.8 & $+14.9$ & 36.1 & $+16.7$ & 42.8 \\
Single-level & $+4.6$ & 0.02 & 0 & $+18.3$ & 0.39 & $+28.7$ & 0.32 \\
ARMS EWMAs & $+2.2$ & 9.2 & 2.5 & $+12.0$ & 34.7 & $+13.1$ & 38.5 \\
\midrule
Cost-blind & $+0.9$ & 8.6 & 4.0 & $+9.0$ & 53.1 & $+2.0$ & 15.2 \\
$\theta=1$ & $+0.8$ & 0.15 & 1.2 & $+4.2$ & 1.8 & $-0.3$ & 2.7 \\
\midrule
Period 10007 & $+2.5$ & 0.07 & 0.01 & $+9.2$ & 0.79 & $+1.5$ & 1.1 \\
\bottomrule
\end{tabular}
\end{table}

Table~\ref{tab:ablation} replaces one part of \textsc{Noah} at a time on GUPS (\S\ref{sec:eval-overflow}), CacheLib (\texttt{graph\_cache\_leader\_fbobj}), and bc-kron.
The estimator variants keep \textsc{Noah}'s cost--benefit model: \emph{raw counts} are the decayed sample counts that \textsc{Noah} pools, equivalent to an EWMA with a 1.5\,s time constant, without the confidence margin ($z=0$); \emph{single-level} fits one Gamma prior to all pages (\S\ref{sec:eval-accuracy}); and \emph{ARMS EWMAs} is ARMS's history-mode score~\cite{yadalam2025arms}, a weighted sum of a short- and a long-term EWMA with ARMS's time constants (0.42 and 4.75\,s), without its phase-change detector, whose role $t_p$ and $\theta$ take.
\emph{Cost-blind} keeps the hierarchical estimates but migrates a page as soon as it crosses the hot/cold threshold ($\theta=0$, $z=0$).

\paragraph{Denoising.}
\emph{Without denoising across pages, \textsc{Noah} thrashes despite its cost--benefit model.}
Raw counts and ARMS's EWMAs are noisy enough that pages near the threshold appear to repay their cost by chance: before GUPS's phase change, they migrate 71$\times$ and 54$\times$ as many pages as \textsc{Noah}, and on CacheLib and bc-kron 12--15$\times$ as many, running 12--17\% slower there.
A single-level prior errs the other way: fitted to a mixture of hot and cold pages, it pulls hot pages toward the mean (\S\ref{sec:design-denoise}, \S\ref{sec:eval-accuracy}), so few appear hot enough to repay a migration; it misses GUPS's phase change entirely and migrates 6--10$\times$ fewer pages than \textsc{Noah} on CacheLib and bc-kron, running 18--29\% slower.

\paragraph{Cost--benefit model.}
\emph{Denoised estimates alone do not prevent thrashing either.}
Migrating as soon as a page crosses the threshold, cost-blind migrates 50$\times$ as many pages as \textsc{Noah} before GUPS's phase change, and 21$\times$ and 4.9$\times$ as many on CacheLib and bc-kron, running up to 9.0\% slower.

\paragraph{Thrashing factor.}
\emph{Adapting $\theta$ lets \textsc{Noah} react to a phase change without thrashing.}
With $\theta$ fixed at 1, \textsc{Noah} migrates only 1.2\,M pages in the 20\,s after GUPS's phase change, against 3.3\,M, and runs 4.2\% slower on CacheLib.

\paragraph{Sampling rate.}
\emph{With fewer samples, \textsc{Noah} becomes conservative rather than thrashing.}
At ARMS's PEBS period of 10007, \textsc{Noah} receives 25$\times$ fewer samples, migrates $3\times$ fewer pages, barely reacts to GUPS's phase change, and runs 1.5--9.2\% slower; on DLRM h40, it falls behind no tiering (\S\ref{sec:eval-apps}).

\paragraph{Overhead.}
\label{sec:eval-overhead}
To isolate \textsc{Noah}'s own cost, we run it in a dry-run mode that makes every decision but migrates nothing, with the whole footprint in the fast tier.
It slows GUPS and bc-kron by 3.3\% and 4.4\% relative to all fast, and CacheLib not at all ($-0.7$\%); this cost is included in all results above.
Its peak RSS is 0.30--0.50\,GiB (0.8--1.7\% of the footprints), mostly a user-level hash table with 24-byte slots; in the kernel, its 4.8--6.2\,M tracked pages would take 13\,bytes each (\S\ref{sec:design-impl}), 59--77\,MiB (0.1--0.3\%).

\section{Conclusion}
Tiering systems thrash in CXL tiered memory, both when the hot set overflows the fast tier and when bandwidth contention inverts the tiers, because they act on noisy PEBS samples and ignore whether a migration will pay off.
\textsc{Noah} removes both causes: a hierarchical Gamma--Poisson model denoises hotness across pages rather than over time, so accuracy no longer costs reaction time, and a persistence-aware cost--benefit model migrates a page only once how long its state has lasted repays the migration cost, scaled by the current thrashing level.
Both forms of thrashing fail this test while pages in a new phase soon pass it, so \textsc{Noah} tells thrashing from phase changes even when the two coexist, and is the only system we evaluate faster than no tiering on every real workload.
It measures tier latencies and migration cost online, so it needs no per-device tuning.

\section*{Acknowledgments}
We thank Liang-Chi Chen and Ping-Ting Liu for their valuable feedback and insightful discussions on this work.

\bibliographystyle{plain}
\bibliography{\jobname}

\end{document}